\pdfoutput=1
\documentclass[conference]{IEEEtran}
\IEEEoverridecommandlockouts

\usepackage{amsmath,amssymb,amsfonts}
\usepackage{algorithmic}
\usepackage{graphicx}
\usepackage{textcomp}
\usepackage{xcolor}

\usepackage[utf8]{inputenc}
\usepackage{cite}
\usepackage{url}
\usepackage{eso-pic}
\usepackage{subcaption}

\usepackage{siunitx}
\DeclareSIUnit{\dBm}{dBm}
\DeclareSIUnit{\Baud}{Baud}
\usepackage{circuitikz}
\usepackage[caption=false]{subfig}
\usepackage{pgfplots}
\pgfplotsset{compat=1.18}
\definecolor{croom}{rgb}{0.00,0.45,0.74}
\definecolor{chot} {rgb}{0.85,0.33,0.10}
\definecolor{chot2}{rgb}{0.49,0.18,0.56} %
\definecolor{csim} {rgb}{0.30,0.30,0.30}
\definecolor{cblue}{rgb}{0.00,0.45,0.74}
\definecolor{cred} {rgb}{0.85,0.33,0.10}
\usetikzlibrary{calc}
\pgfplotsset{
  s21/.style={solid,  line width=1.0pt},
  s11/.style={dashed, line width=0.8pt},
  s22/.style={dotted, line width=0.9pt},
}

\definecolor{c20}{rgb}{0.00,0.45,0.74}    %
\definecolor{c80a}{rgb}{0.85,0.33,0.10}   %
\definecolor{c80b}{rgb}{0.93,0.55,0.30}   %
\definecolor{c120a}{rgb}{0.49,0.18,0.56}  %
\definecolor{c120b}{rgb}{0.70,0.35,0.75}  %

\makeatletter

\DeclareRobustCommand*{\RWWauthorrefmark}[1]{\raisebox{0pt}[0pt][0pt]{\textsuperscript{#1}}}%

\makeatother

\begin{document}
\AddToShipoutPictureFG*{%
\AtPageLowerLeft{%
\put(\LenToUnit{\dimexpr(\paperwidth-\textwidth)/2\relax},\LenToUnit{24pt}){%
\parbox[b]{\textwidth}{%
\rule{\textwidth}{0.4pt}\par\vspace{2pt}%
\fontsize{7.5}{9}\selectfont
Accepted for presentation at the 2027 IEEE Radio and Wireless Week (RWW), Tampa, FL, USA.
\copyright~2027 IEEE. Personal use of this material is permitted. Permission from IEEE must be obtained for all other uses, in any current or future media, including reprinting/republishing this material for advertising or promotional purposes, creating new collective works, for resale or redistribution to servers or lists, or reuse of any copyrighted component of this work in other works.}}}}

\title{Temperature-Dependent Linearity Behaviour in a Q-Band SiGe BiCMOS Power Amplifier for SATCOM}

\author{%
\IEEEauthorblockN{%
Simon Klimenko\RWWauthorrefmark{\#1},
Anil Aslan\RWWauthorrefmark{\#2},
Tai-Yu Kuo\RWWauthorrefmark{\#3},
Alexander Haag\RWWauthorrefmark{\$4},
Kateryna Smirnova\RWWauthorrefmark{*5},
Ahmet Cagri Ulusoy\RWWauthorrefmark{\#6}
}%
\IEEEauthorblockA{%
\RWWauthorrefmark{\#}Institute of Radio Frequency Engineering and Electronics, Karlsruhe Institute of Technology, Karlsruhe, Germany\\
\RWWauthorrefmark{\$}milli IC GmbH, Karlsruhe, Germany\\
\RWWauthorrefmark{*}Aerodata AG, Brunswick, Germany\\
\{\RWWauthorrefmark{1}simon.klimenko, \RWWauthorrefmark{2}anil.aslan, \RWWauthorrefmark{3}tai-yu.kuo, \RWWauthorrefmark{6}cagri.ulusoy\}@kit.edu\\
\RWWauthorrefmark{4}alexander.haag@milli-ic.com, \RWWauthorrefmark{5}kateryna.smirnova@aerodata.de\\
}%
}%

\maketitle

\begin{abstract}
This paper presents the design of a linearity optimized Q-Band power amplifier
for SATCOM applications and an investigation
of its temperature-dependent linearity. The PA achieves $\boldsymbol{P_{\mathrm{SAT}}}$ = 23\,dBm
with a $\boldsymbol{\mathrm{PAE}_{\mathrm{max}}}$ of 23\,\%  and a \textbf{linear output power} of 18\,dBm with 12.3\,\%
\textbf{efficiency} for a 400\,MBaud 64-QAM signal. Small-signal and CW measurements are presented for room temperature and $\boldsymbol{80\,^{\circ}\text{C}}$. AM/AM and AM/PM curves are measured at temperatures up to $\boldsymbol{120\,^{\circ}\text{C}}$, with a comparison between constant-current and constant-voltage bias. Two-tone measurements with different tone spacings and modulated measurements are presented for room temperature and $\boldsymbol{80\,^{\circ}\text{C}}$. The degradation of linearity over temperature is shown.
\end{abstract}


\section{Introduction}
Communications standards have been targeting higher frequencies in
recent years. SATCOM is no exception to this trend, with recent
research moving towards the Q/V-Band~\cite{ESCALAS,QVWilkinson}.
In that band, higher bandwidths can be leveraged to achieve higher data
rates and satisfy increasing demand for satellite-based high-speed
communications.

The power amplifier (PA) is a crucial building block in wireless
communication systems. As it is typically the most power-hungry block,
the efficiency of the whole system depends on the power added
efficiency (PAE) of the PA. Additionally, the PA needs sufficient linearity  to keep signal distortion low enough to close the link reliably. Especially with modern communications standards such as 64-QAM, the back-off efficiency
and linearity requirements are increasing.

As Low-Earth-Orbit (LEO) satellites travel around the Earth multiple times within a 24-hour
period, they experience multiple hot--cold cycles due to their relative
position to the Sun and to the reflected radiation from Earth. It is
necessary to reduce the temperature swing experienced by the
components through thermal isolation, additional radiators, and the
choice of orbit and attitude of the satellite itself. This complicates the system-level design~\cite{ThermalSatDesign}.
For the payload needed for wireless communications, there are
additional constraints. A phased array needs to be oriented towards
Earth and MMICs should be placed closer to the antenna to reduce
routing losses.

For space-based applications, GaN or GaAs MMICs are typically the
preferred choice for PAs, as they provide high output power levels
efficiently. However, as systems have been moving towards a
phased-array-based approach, the higher integrability of SiGe BiCMOS
PAs has emerged
as a key advantage~\cite{ESCALAS}. Being able to fabricate the PA on
the same die as the rest of the front-end can provide a
reduction in cost when a sufficient number of elements is required. This
is the case in beamforming-based LEO constellations.

Deploying a SiGe PA across a wide temperature range may
therefore reduce system costs through possible integration with other
SiGe-based components and a reduction in complexity regarding the
thermal management of the payload. In this paper, we present the design
of a PA in a \SI{130}{\nano\metre} SiGe BiCMOS technology. Measurements regarding the linear performance of the PA over different
temperature levels are presented. Lastly, a brief conclusion is given.

\section{Design}
\begin{figure*}[t]
    \centering
    \scalebox{0.8}{\input{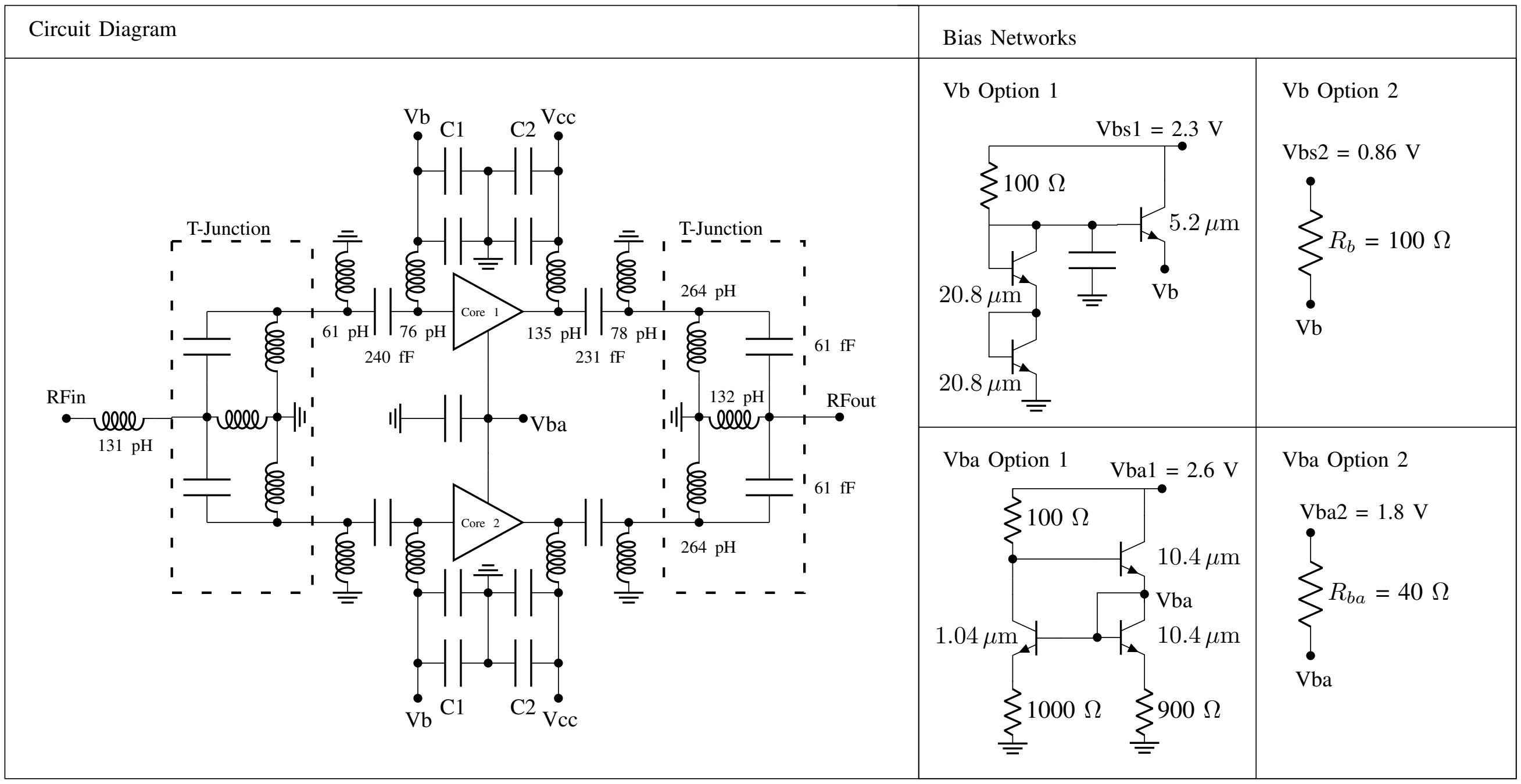}}
    \caption{Schematic representation of the presented PA with LCL-matching and T-junction power combining. The T-junction is identical for input and output. Bias circuits for CE and CB devices in the PA core are also shown.}
    \label{fig:circuit}
\end{figure*}
The presented PA consists of two cores based on the cascode topology, which are power
combined using an LCL-based T-junction to almost double the output power.
The cascode topology is chosen to increase the possible voltage swing and
thus increase the output power further.

In \cite{LinQBandHaag} it is shown that the efficiency and linearity of a PA
can be improved by a two-tone load-pull optimization. A similar approach was carried out for this
PA to arrive at an optimal load impedance of $(8 + \mathrm{j}8)\,\Omega$.

To reduce memory effects, large capacitors $C_1 = \SI{52}{\pico\farad}$ and $C_2 = \SI{64}{\pico\farad}$ were chosen in the
bypass network. Two-tone simulation shows that for \SI{100}{\mega\hertz} tone spacing
the sideband imbalance decreases to  $-2.4$ dB at $-25$ dBc IMD3 distance when increasing the values of $C_1$ and $C_2$, up to a point of diminishing returns. This
indicates reduced memory effects \cite{Carvalho}.

The schematic view of the whole PA and bias circuits can be
seen in Fig.~\ref{fig:circuit} while a chip photo is shown in Fig.~\ref{fig:Foto}.

\subsection{Cascode Design}

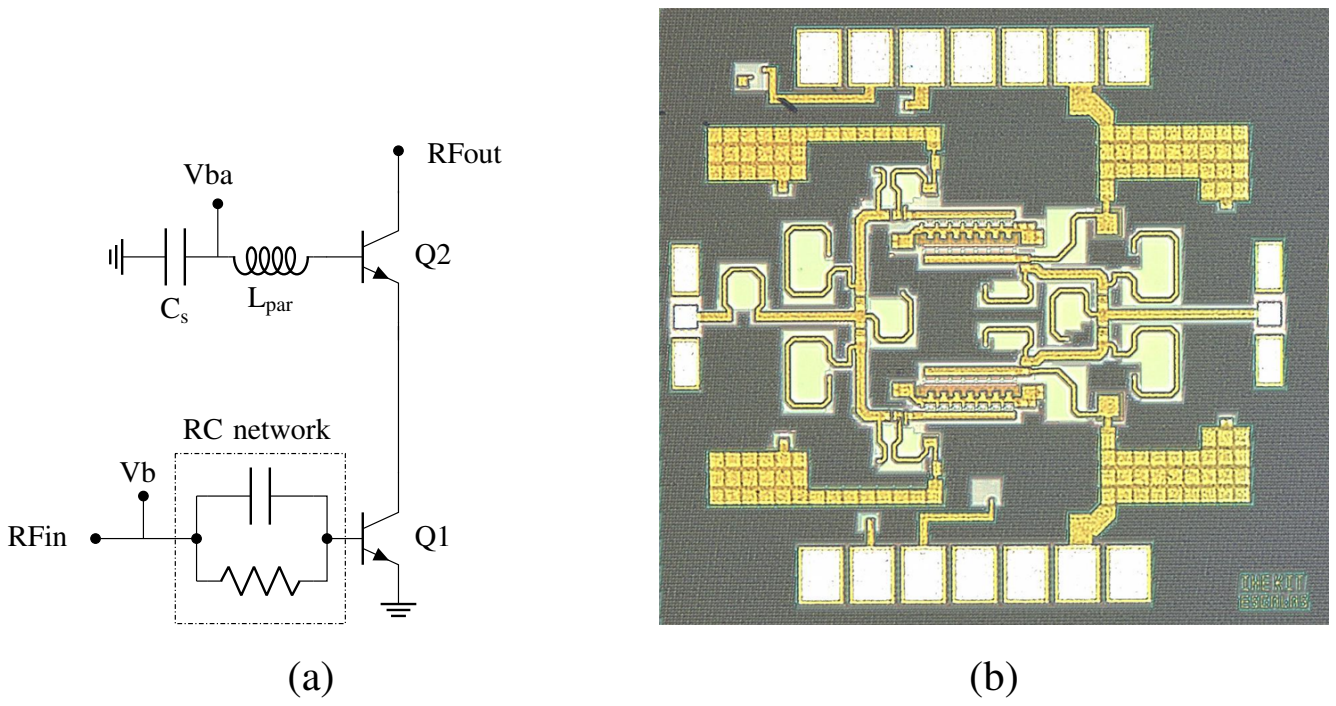
\begin{figure}[!t]
    \centering
    \begin{subfigure}[b]{0.48\columnwidth}
        \centering
        \resizebox{\linewidth}{!}{\begin{tikzpicture}[transform shape]
	\node[npn](N1) at (8, 4){} node[anchor=west] at (N1.text){$\text{Q1}$};
	\node[npn](N2) at (8, 7.313){} node[anchor=west] at (N2.text){$\text{Q2}$};
	\node[tlground] at (8, 3.23){};
	\node[circ] at (8, 8.562){};
	\draw (8, 8.062) -- (8, 8.562);
	\node[tlground, rotate=-90] at (4.75, 7.313){};
	\draw (7, 4.5) to[capacitor, /tikz/circuitikz/bipoles/length=1.12cm] (5.75, 4.5);
	\draw (6, 7.313) to[capacitor, /tikz/circuitikz/bipoles/length=1.12cm, l={$\text{C$_{\text{s}}$}$}] (4.75, 7.313);
	\draw (7, 7.313) -- (7.16, 7.313);
	\draw (7, 3.5) to[american resistor, /tikz/circuitikz/bipoles/length=1.12cm] (5.75, 3.5);
	\draw (8, 6.543) -| (8, 6.333);
	\draw (7.16, 4) |- (7, 4.5);
	\draw (7, 3.5) -| (7.16, 4);
	\draw (5.625, 4.5) -| (5.625, 3.5);
	\draw (5.625, 4) |- (4.5, 4);
	\node[shape=rectangle, minimum width=2.465cm, minimum height=0.715cm] at (9.375, 8.5){} node[anchor=north west, align=left, text width=2.077cm, inner sep=6pt] at (8.125, 8.875){RFout};
	\node[shape=rectangle, minimum width=1.09cm, minimum height=0.715cm] at (3.75, 4){} node[anchor=north west, align=left, text width=0.702cm, inner sep=6pt] at (3.187, 4.375){RFin};
	\node[circ] at (7.16, 4){};
	\node[circ] at (5.625, 4){};
	\node[circ] at (4.437, 4){};
	\draw (5.75, 3.5) -- (5.625, 3.5);
	\draw (5.75, 4.5) -- (5.625, 4.5);
	\draw (6, 7.313) to[cute inductor, mirror, l_={$\text{L$_{\text{par}}$}$}] (7, 7.313);
	\draw (5.875, 7.313) -- (5.875, 7.938);
	\node[circ] at (5.875, 7.938){};
	\node[shape=rectangle, minimum width=1.09cm, minimum height=0.465cm] at (5.812, 8.375){} node[anchor=north west, align=left, text width=0.702cm, inner sep=6pt] at (5.25, 8.625){Vba};
	\draw (8, 4.77) -- (8, 6.5);
	\draw[dash pattern={on 1.6pt off 0.8pt on 0.4pt off 0.8pt}] (5.375, 5) -- (5.375, 3) -- (7.375, 3) -- (7.375, 5) |- (5.375, 5);
	\node[shape=rectangle, minimum width=3.09cm, minimum height=0.902cm] at (6.812, 5.156){} node[anchor=north west, align=left, text width=2.702cm, inner sep=6pt] at (5.25, 5.625){RC  network};
	\draw (5, 4) -- (5, 4.5);
	\node[circ] at (5, 4.5){};
	\node[shape=rectangle, minimum width=1.09cm, minimum height=0.465cm] at (5.062, 4.875){} node[anchor=north west, align=left, text width=0.702cm, inner sep=6pt] at (4.5, 5.125){Vb};
\end{tikzpicture}}
        \caption{}
        \label{fig:Core}
    \end{subfigure}
    \hfill
    \begin{subfigure}[b]{0.50\columnwidth}
        \centering
        \includegraphics[width=\linewidth]{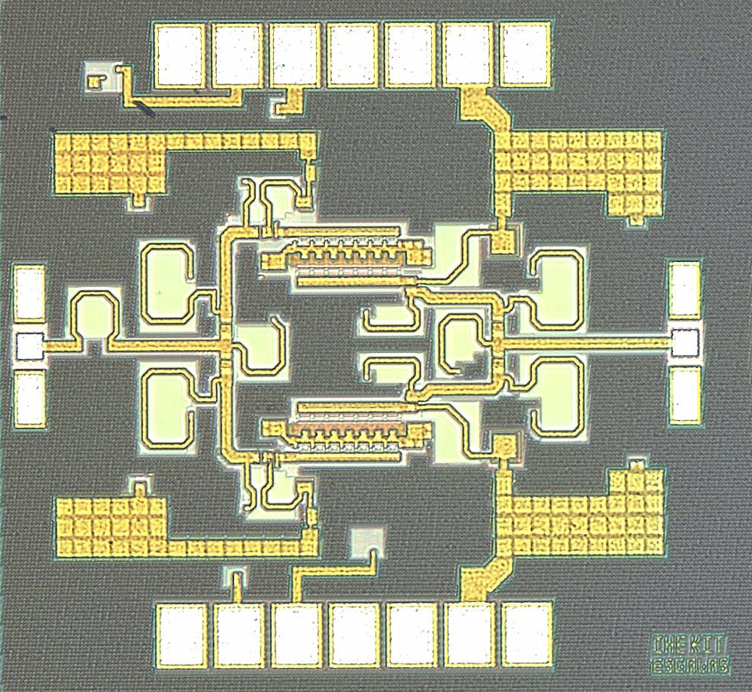}
        \caption{}
        \label{fig:Foto}
    \end{subfigure}
    \caption{Schematic of the PA core (a) and chip microphotograph (b). The whole PA,
    including pads, measures \SI{1200}{\micro\meter} by \SI{1100}{\micro\meter} for a total area of \SI{1.32}{\milli\meter\squared}.}
    \label{fig:full}
\end{figure}

A schematic of the amplifier core can be seen in Fig.~\ref{fig:Core}. For sizing, the core was
scaled up in layout and EM-simulated until diminishing returns in output power
and PAE were observed. The size of $Q_1$ and $Q_2$ was chosen
to be 7x10 fingers for a total emitter length of \SI{72.8}{\micro\meter}.

As the core is physically large due to the targeted output power, the
unwanted inductance $L_{\mathrm{par}}$ gets large enough to destabilize the circuit if the RF path
to ground is not short enough. For this reason \SI{450}{\femto\farad}
capacitors to ground are nestled inside the core for each device, additionally to larger
capacitors at both ends of the core. To stabilize the PA for low frequencies as well, an
RC-network is used at the input of the CE-device. The PA operates from a $V_{\mathrm{CC}}$ of \SI{3.3}{\volt} and is biased in class AB to yield the most efficient performance at an IMD3
level of \SI{-25}{\deci\bel c}, determined by two-tone simulation with \SI{100}{\mega\hertz} tone spacing.

\subsection{Bias Circuits}
For the CB and CE devices, bias circuits are designed and shown in Fig.~\ref{fig:circuit}. To keep flexibility when measuring, resistive bias options are implemented as well.
For the CE-bias a Complementary To Absolute Temperature (CTAT) circuit is chosen. As the junction temperature $T_{\mathrm{j}}$ increases, the saturation current $I_{\mathrm{s}}$ rises, which increases the collector current $I_{\mathrm{C}}$ if $V_{\mathrm{BE}}$ is kept constant. The circuit labeled Vb option 1 adapts the bias voltage $V_{\mathrm{b}}$ down to keep $I_{\mathrm{C}}$ stable over temperature. As the $g_{\mathrm{m}}$ is also dependent on temperature, keeping $I_{\mathrm{C}}$ constant over large temperature variations will decrease the gain of the PA at high temperatures.

For the upper base the bias circuit should provide a low impedance to the CB-base. The circuit labeled Vba option 1, used here, is presented in \cite{BaseBiasCircuit}. Presenting a low base impedance raises the breakdown voltage toward $BV_{\mathrm{CBO}}$, which is higher than $BV_{\mathrm{CEO}}$. The bias circuit used in this design presents an impedance of around \SI{40}{\ohm} to the transistor base. There exists a trade-off, as lowering the impedance presented by the bias circuit also increases its current draw, which in turn increases the power consumption.

\section{Measurement}
\subsection{Small Signal Results}
\begin{figure}[t]
\centering
\begin{tikzpicture}
\begin{axis}[
    width=0.9\linewidth,
    height=0.7\linewidth,
    xmin=30, xmax=50,
    ymin=-20, ymax=20,
    xlabel={Frequency (GHz)},
    ylabel={Magnitude (dB)},
    label style={font=\footnotesize},
    tick label style={font=\footnotesize},
    grid=major,
    grid style={gray!30},
    enlarge x limits=false,
    legend style={
        font=\tiny,
        at={(0.98,0.50)}, anchor=east,
        fill=white, fill opacity=0.9, text opacity=1,
        draw=gray!60,
        inner sep=1.5pt,
        /tikz/every even column/.append style={column sep=0.15cm},
    },
    legend columns=2,
    legend cell align=left,
]

\addplot[forget plot, s21, croom, mark=o, mark size=1.5pt, mark repeat=60, mark phase=5,
    mark options={solid, fill=white}]
    table[col sep=tab, x=freq, y=S21_room]{plots/data/meas_data.dat};
\addplot[forget plot, s21, chot, mark=square, mark size=1.5pt, mark repeat=60, mark phase=20,
    mark options={solid}]
    table[col sep=tab, x=freq, y=S21_hot]{plots/data/meas_data.dat};
\addplot[forget plot, s21, csim, mark=triangle, mark size=1.5pt, mark repeat=25, mark phase=8,
    mark options={solid}]
    table[col sep=tab, x index=0, y index=1]{plots/data/sparam_S21.txt};
\addplot[forget plot, s21, chot2, mark=diamond, mark size=1.5pt, mark repeat=60, mark phase=35,
    mark options={solid}]
    table[col sep=tab, x index=0, y index=2]{plots/data/bias2_hot.dat};

\addplot[forget plot, s11, croom, mark=o, mark size=1.5pt, mark repeat=60, mark phase=5,
    mark options={solid, fill=white}]
    table[col sep=tab, x=freq, y=S11_room]{plots/data/meas_data.dat};
\addplot[forget plot, s11, chot, mark=square, mark size=1.5pt, mark repeat=60, mark phase=20,
    mark options={solid}]
    table[col sep=tab, x=freq, y=S11_hot]{plots/data/meas_data.dat};
\addplot[forget plot, s11, csim, mark=triangle, mark size=1.5pt, mark repeat=25, mark phase=8,
    mark options={solid}]
    table[col sep=tab, x index=0, y index=1]{plots/data/sparam_S11.txt};
\addplot[forget plot, s11, chot2, mark=diamond, mark size=1.5pt, mark repeat=60, mark phase=35,
    mark options={solid}]
    table[col sep=tab, x index=0, y index=1]{plots/data/bias2_hot.dat};

\addplot[forget plot, s22, croom, mark=o, mark size=1.5pt, mark repeat=60, mark phase=5,
    mark options={solid, fill=white}]
    table[col sep=tab, x=freq, y=S22_room]{plots/data/meas_data.dat};
\addplot[forget plot, s22, chot, mark=square, mark size=1.5pt, mark repeat=60, mark phase=20,
    mark options={solid}]
    table[col sep=tab, x=freq, y=S22_hot]{plots/data/meas_data.dat};
\addplot[forget plot, s22, csim, mark=triangle, mark size=1.5pt, mark repeat=25, mark phase=8,
    mark options={solid}]
    table[col sep=tab, x index=0, y index=1]{plots/data/sparam_S22.txt};
\addplot[forget plot, s22, chot2, mark=diamond, mark size=1.5pt, mark repeat=60, mark phase=35,
    mark options={solid}]
    table[col sep=tab, x index=0, y index=3]{plots/data/bias2_hot.dat};

\draw[gray!60, thick] (axis cs:35,12) circle [radius=0.3cm];
\node[font=\scriptsize, anchor=south] at (axis cs:35,12) [yshift=-0.65cm] {$S_{21}$};

\draw[gray!60, thick] (axis cs:40,-15) circle [radius=0.3cm];
\node[font=\scriptsize, anchor=south] at (axis cs:40,-15) [yshift=0.25cm] {$S_{11}$};

\draw[gray!60, thick] (axis cs:35,-5) circle [radius=0.3cm];
\node[font=\scriptsize, anchor=south] at (axis cs:35,-5) [yshift=0.25cm] {$S_{22}$};

\addlegendimage{croom, solid, line width=0.8pt, mark=o, mark size=1.5pt, mark options={solid, fill=white}}
\addlegendentry{$25\,^{\circ}$C}
\addlegendimage{chot, solid, line width=0.8pt, mark=square, mark size=1.5pt, mark options={solid}}
\addlegendentry{$80\,^{\circ}$C}
\addlegendimage{csim, solid, line width=0.8pt, mark=triangle, mark size=1.5pt, mark options={solid}}
\addlegendentry{Sim}
\addlegendimage{chot2, solid, line width=0.8pt, mark=diamond, mark size=1.5pt, mark options={solid}}
\addlegendentry{$80\,^{\circ}$C IC const.}

\end{axis}
\end{tikzpicture}
\caption{Measured S-parameter thermal analysis: $25\,^{\circ}$C vs.\ constant
$V_{\mathrm{BE}}$ at $80\,^{\circ}$C vs.\ constant $I_{\mathrm{C}}$ at
$80\,^{\circ}$C vs.\ simulation at room temperature.}
\label{fig:sparam_thermal}
\end{figure}
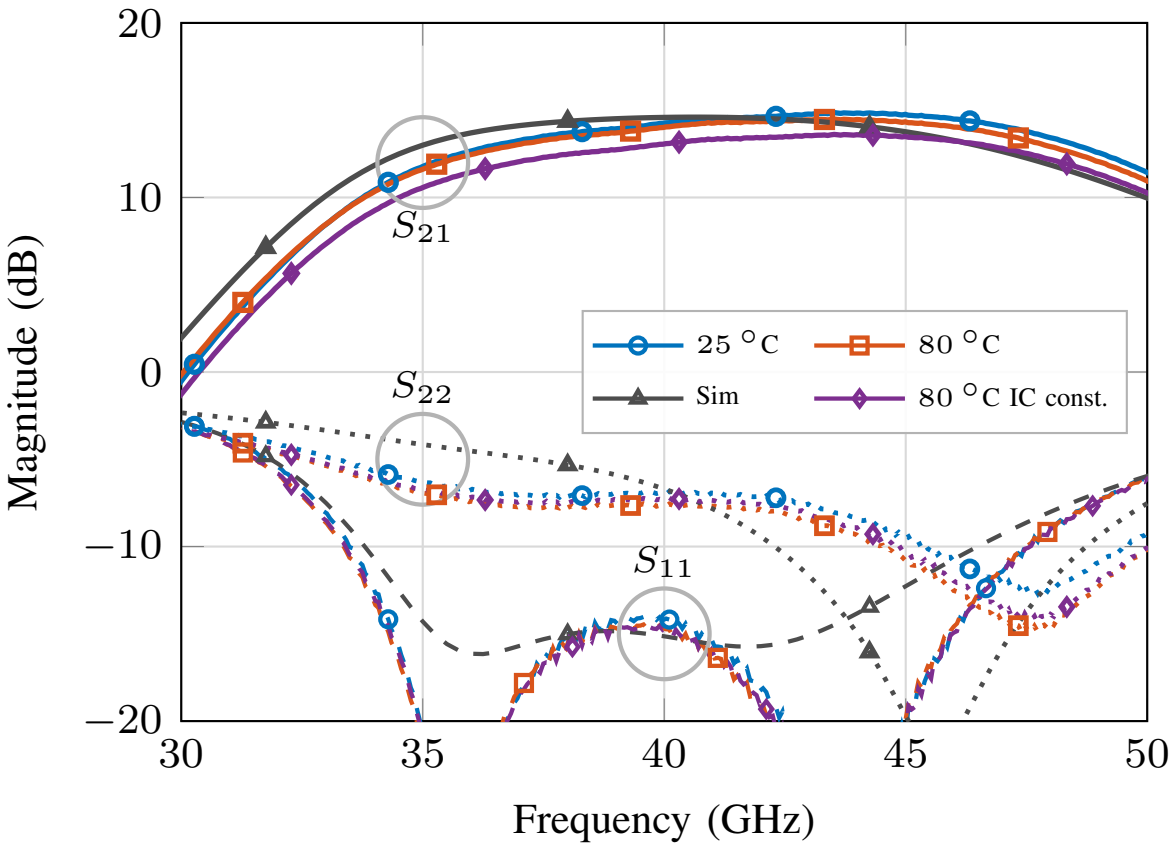
In Fig.~\ref{fig:sparam_thermal} the S-parameters of the PA are shown.
Measurements were performed at $25\,^{\circ}$C and $80\,^{\circ}$C ambient
temperature set by a thermal chuck. For the $80\,^{\circ}$C case two curves are shown. In one the
base--emitter voltage $V_{\mathrm{BE}}$ is held constant over temperature by using Vb option 2. As the bias circuit Vb option 1 does not hold $I_{\mathrm{C}}$ constant perfectly, for the other curve an ideal constant $I_{\mathrm{C}}$ bias is emulated by using Vb option 2 and reducing the bias voltage until $I_{\mathrm{C}}$ at $80\,^{\circ}$C is the same as at $25\,^{\circ}$C.

At room temperature the PA achieves $13.8$~dB gain and
$\left| S_{11} \right| > 15$~dB return loss across the relevant SATCOM downlink band from
$37.5$~GHz to $42.5$~GHz. Increasing the ambient temperature to
$80\,^{\circ}$C does not significantly change the small-signal results when
$V_{\mathrm{BE}}$ is kept constant. If $I_{\mathrm{C}}$ is kept constant
instead, the increase of the thermal voltage $U_{\mathrm{T}}$ with
temperature is not compensated by a higher $I_{\mathrm{C}}$, which leads to
lower $g_{\mathrm{m}}$ and approximately $1.2$~dB lower $S_{21}$ across the
band.

\subsection{One-Tone Results}
\begin{figure}[t]
\centering
\begin{tikzpicture}

\begin{axis}[
    name=gainax,
    width=1.1in,
    height=0.75in,
    scale only axis,
    xmin=-10, xmax=15,
    ymin=5, ymax=20,
    xlabel={Input Power (dBm)},
    ylabel={Gain (dB)},
    title={\footnotesize (a) Gain and PAE},
    label style={font=\footnotesize},
    tick label style={font=\scriptsize},
    axis y line*=left,
    axis x line*=bottom,
    grid=major,
    grid style={gray!30},
]
\addplot[csim, dashed, line width=0.8pt, mark=none] coordinates {
    (-10.00,14.54) (0.00,14.20) (5.00,13.56) (10.00,11.64) (20.00,3.52)
};
\addplot[croom, solid, line width=1.0pt, mark=*, mark size=1.2pt,
    mark options={fill=croom}] coordinates {
    (-8.30,14.45) (-6.30,14.45) (-4.30,14.39) (-2.30,14.35)
    (-0.30,14.25) (1.70,14.07) (3.70,13.85) (5.70,13.55)
    (7.70,12.70) (9.70,12.05) (11.70,10.82) (13.70,9.25)
};
\addplot[chot, solid, line width=1.0pt, mark=square*, mark size=1.2pt,
    mark options={fill=chot}] coordinates {
    (-6.30,14.65) (-4.30,14.65) (-2.30,14.65) (-0.30,14.55)
    (1.70,14.45) (3.70,14.25) (5.70,13.65) (7.70,12.75)
    (9.70,11.75) (11.70,10.45) (13.70,8.95)
};
\end{axis}

\begin{axis}[
    width=1.1in,
    height=0.75in,
    scale only axis,
    at={(gainax.south west)}, anchor=south west,
    xmin=-10, xmax=15,
    ymin=0, ymax=35,
    ylabel={PAE (\%)},
    label style={font=\footnotesize},
    tick label style={font=\scriptsize},
    axis y line*=right,
    axis x line=none,
]
\addplot[csim, dotted, line width=0.8pt, mark=none] coordinates {
    (-4.00,3.23) (1.00,8.47) (7.00,19.60)
    (10.00,23.00) (11.00,23.10) (20.00,12.40)
};
\addplot[croom, dashed, line width=0.8pt, mark=*, mark size=1.2pt,
    mark options={fill=croom}] coordinates {
    (-8.30,0.95) (-6.30,1.49) (-4.30,2.29) (-2.30,3.52)
    (-0.30,5.29) (1.70,7.58) (3.70,10.66) (5.70,14.86)
    (7.70,17.37) (9.70,21.26) (11.70,22.07) (13.70,21.07)
};
\addplot[chot, dashed, line width=0.8pt, mark=square*, mark size=1.2pt,
    mark options={fill=chot}] coordinates {
    (-6.30,1.14) (-4.30,1.81) (-2.30,2.82) (-0.30,4.30)
    (1.70,6.62) (3.70,9.73) (5.70,12.74) (7.70,15.83)
    (9.70,18.80) (11.70,20.01) (13.70,20.20)
};
\end{axis}

\begin{axis}[
    name=dcax,
    at={(gainax.south east)}, anchor=south west,
    xshift=2 cm,
    width=1.1in,
    height=0.75in,
    scale only axis,
    xmin=-10, xmax=15,
    ymin=120, ymax=260,
    xlabel={Input Power (dBm)},
    ylabel={DC Current (mA)},
    title={\footnotesize (b) DC current consumption},
    label style={font=\footnotesize},
    tick label style={font=\scriptsize},
    grid=major,
    grid style={gray!30},
]
\addplot[croom, solid, line width=1.0pt, mark=*, mark size=1.5pt,
    mark options={fill=croom}] coordinates {
    (-8.30,127) (-6.30,128) (-4.30,130) (-2.30,133) (-0.30,137)
    (1.70,145) (3.70,155) (5.70,164) (7.70,181) (9.70,200)
    (11.70,225) (13.70,250)
};
\addplot[chot, solid, line width=1.0pt, mark=square*, mark size=1.5pt,
    mark options={fill=chot}] coordinates {
    (-8.30,175) (-6.30,175) (-4.30,175) (-2.30,178) (-0.30,181)
    (1.70,182) (3.70,187) (5.70,196) (7.70,201) (9.70,210)
    (11.70,226) (13.70,241)
};
\end{axis}

\begin{axis}[
    at={($(gainax.south)!0.5!(dcax.south)$)},
    anchor=north,
    yshift=-0.8cm,
    width=0pt, height=0pt,
    scale only axis,
    axis lines=none, ticks=none,
    xmin=0, xmax=1, ymin=0, ymax=1,
    legend style={
        font=\tiny,
        anchor=north,
        fill=white,
        draw=gray!60,
        inner sep=1.5pt,
        /tikz/every even column/.append style={column sep=0.12cm},
    },
    legend columns=4,
    legend cell align=left,
]
\addlegendimage{csim, dashed, line width=0.8pt, mark=none}
\addlegendentry{Gain (Sim)}
\addlegendimage{croom, solid, line width=1.0pt, mark=*, mark size=1.2pt, mark options={fill=croom}}
\addlegendentry{Gain ($25\,^{\circ}$C)}
\addlegendimage{chot, solid, line width=1.0pt, mark=square*, mark size=1.2pt, mark options={fill=chot}}
\addlegendentry{Gain ($80\,^{\circ}$C)}
\addlegendimage{csim, dotted, line width=0.8pt, mark=none}
\addlegendentry{PAE (Sim)}
\addlegendimage{croom, dashed, line width=0.8pt, mark=*, mark size=1.2pt, mark options={fill=croom}}
\addlegendentry{PAE ($25\,^{\circ}$C)}
\addlegendimage{chot, dashed, line width=0.8pt, mark=square*, mark size=1.2pt, mark options={fill=chot}}
\addlegendentry{PAE ($80\,^{\circ}$C)}
\addlegendimage{croom, solid, line width=1.0pt, mark=*, mark size=1.5pt, mark options={fill=croom}}
\addlegendentry{$I_{\mathrm{DC}}$ ($25\,^{\circ}$C)}
\addlegendimage{chot, solid, line width=1.0pt, mark=square*, mark size=1.5pt, mark options={fill=chot}}
\addlegendentry{$I_{\mathrm{DC}}$ ($80\,^{\circ}$C)}
\end{axis}

\end{tikzpicture}
\caption{Measured PA performance at \SI{39}{\giga\hertz} vs.\ input power at $25\,^{\circ}$C and $80\,^{\circ}$C:
(a) gain and PAE, (b) DC current consumption.}
\label{fig:pa_perf}
\end{figure}
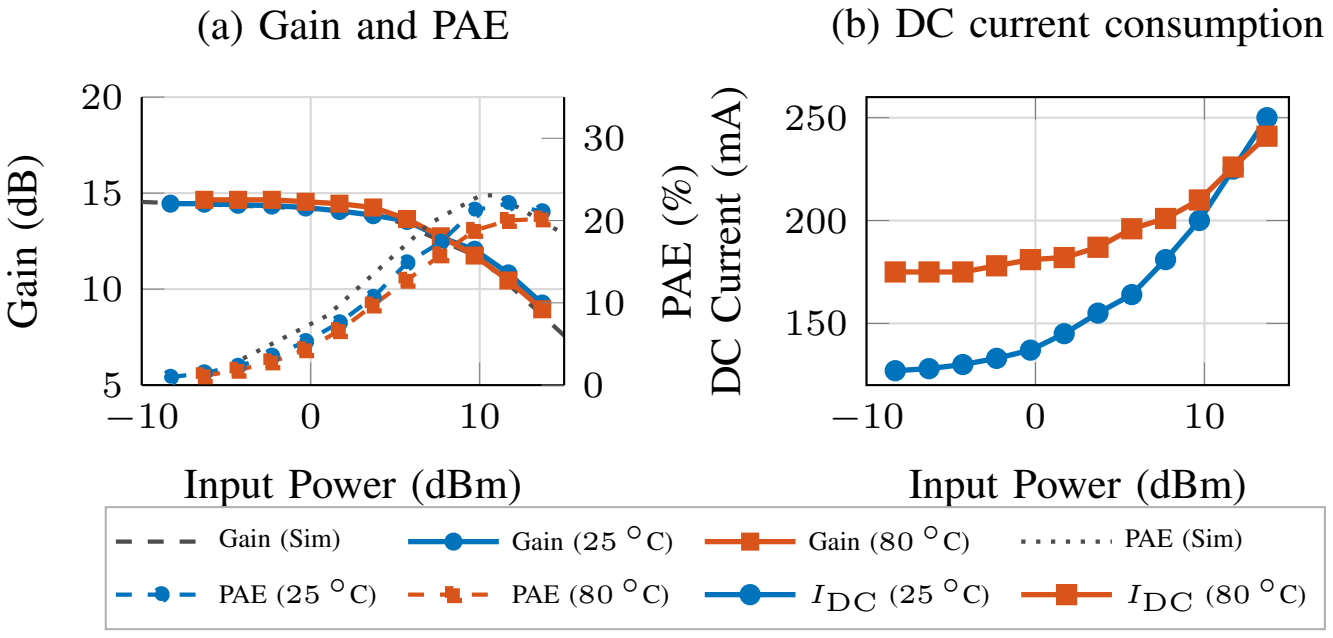

Fig.~\ref{fig:pa_perf} shows the single-tone measurement results at
$25\,^{\circ}$C and $80\,^{\circ}$C. The hot-case measurements were
performed with constant $V_{\mathrm{BE}}$ bias over the resistor, so the gain remains similar
between both temperatures. The $I_{\mathrm{DC}}$ is higher at elevated
temperature due to the effects described above. However, it equalises with
the $25\,^{\circ}$C case at higher input power levels. This means that the degradation
in PAE under constant $V_{\mathrm{BE}}$ bias is less severe than might be
expected from the quiescent current alone. The PA achieves approximately
$14$~dB of small-signal gain with a $\mathrm{PAE}_{\mathrm{max}}$ of
$23\,\%$ at $25\,^{\circ}$C and $21\,\%$ at $80\,^{\circ}$C.

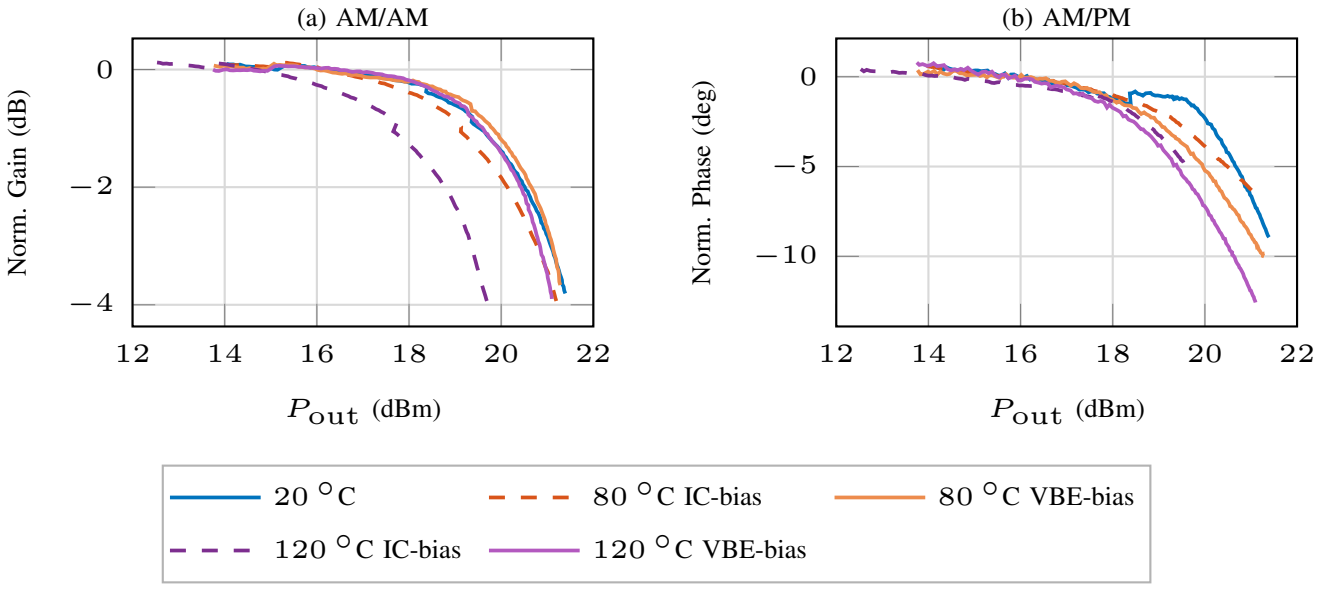
\begin{figure}[t]
\centering
\begin{tikzpicture}

\begin{axis}[
    name=amam,
    width=1.2in,
    height=0.75in,
    scale only axis,
    xmin=12, xmax=22,
    xlabel={\tiny $P_{\mathrm{out}}$ (dBm)},
    ylabel={\tiny Norm.\ Gain (dB)},
    title={\tiny (a) AM/AM},
    label style={font=\tiny},
    tick label style={font=\tiny},
    grid=major,
    grid style={gray!30},
    every axis title/.style={at={(0.5,1)}, above, yshift=-2pt},
]
\addplot[forget plot, c20,   solid,  line width=0.7pt]
    table[col sep=tab, x=Pout, y=Gain]{plots/data/20deg2_pgf.dat};
\addplot[forget plot, c80a,  dashed, line width=0.7pt]
    table[col sep=tab, x=Pout, y=Gain]{plots/data/80d1b_pgf.dat};
\addplot[forget plot, c80b,  solid,  line width=0.7pt]
    table[col sep=tab, x=Pout, y=Gain]{plots/data/80deg2_pgf.dat};
\addplot[forget plot, c120a, dashed, line width=0.7pt]
    table[col sep=tab, x=Pout, y=Gain]{plots/data/120d4b_pgf.dat};
\addplot[forget plot, c120b, solid,  line width=0.7pt]
    table[col sep=tab, x=Pout, y=Gain]{plots/data/120deg2_pgf.dat};
\end{axis}

\begin{axis}[
    name=ampm,
    at={(amam.outer south east)}, anchor=outer south west,
    xshift=0.3cm,
    width=1.2in,
    height=0.75in,
    scale only axis,
    xmin=12, xmax=22,
    xlabel={\tiny $P_{\mathrm{out}}$ (dBm)},
    ylabel={\tiny Norm.\ Phase (deg)},
    title={\tiny (b) AM/PM},
    label style={font=\tiny},
    tick label style={font=\tiny},
    grid=major,
    grid style={gray!30},
    every axis title/.style={at={(0.5,1)}, above, yshift=-2pt},
]
\addplot[forget plot, c20,   solid,  line width=0.7pt]
    table[col sep=tab, x=Pout, y=Phase]{plots/data/20deg2_pgf.dat};
\addplot[forget plot, c80a,  dashed, line width=0.7pt]
    table[col sep=tab, x=Pout, y=Phase]{plots/data/80d1b_pgf.dat};
\addplot[forget plot, c80b,  solid,  line width=0.7pt]
    table[col sep=tab, x=Pout, y=Phase]{plots/data/80deg2_pgf.dat};
\addplot[forget plot, c120a, dashed, line width=0.7pt]
    table[col sep=tab, x=Pout, y=Phase]{plots/data/120d4b_pgf.dat};
\addplot[forget plot, c120b, solid,  line width=0.7pt]
    table[col sep=tab, x=Pout, y=Phase]{plots/data/120deg2_pgf.dat};
\end{axis}

\begin{axis}[
    at={($(amam.outer south)!0.5!(ampm.outer south)$)},
    anchor=north,
    yshift=-0.15cm,
    width=0pt, height=0pt,
    scale only axis,
    axis lines=none, ticks=none,
    xmin=0, xmax=1, ymin=0, ymax=1,
    legend style={
        font=\tiny,
        anchor=north,
        fill=white,
        draw=gray!60,
        inner sep=1pt,
        /tikz/every even column/.append style={column sep=0.1cm},
    },
    legend columns=3,
    legend cell align=left,
]
\addlegendimage{c20,   solid,  line width=0.7pt}
\addlegendentry{$20\,^{\circ}$C}
\addlegendimage{c80a,  dashed, line width=0.7pt}
\addlegendentry{$80\,^{\circ}$C IC-bias}
\addlegendimage{c80b,  solid,  line width=0.7pt}
\addlegendentry{$80\,^{\circ}$C VBE-bias}
\addlegendimage{c120a, dashed, line width=0.7pt}
\addlegendentry{$120\,^{\circ}$C IC-bias}
\addlegendimage{c120b, solid,  line width=0.7pt}
\addlegendentry{$120\,^{\circ}$C VBE-bias}
\end{axis}

\end{tikzpicture}
\caption{Measured AM/AM and AM/PM characteristics at \SI{39}{\giga\hertz} across temperature.}
\label{fig:amam_ampm}
\end{figure}

To better characterize the nonlinear behaviour of the PA over temperature
and different bias options, AM/AM and AM/PM curves are shown in
Fig.~\ref{fig:amam_ampm}. For constant $I_{\mathrm{C}}$ it can be seen
that $P_{\mathrm{1dB}}$ decreases. This effect is especially pronounced for
$120\,^{\circ}$C. If $V_{\mathrm{BE}}$ is held constant the AM/AM curves
show little change. The AM/PM curves are similar for both types of biasing.
With increasing temperature the AM/PM nonlinearity increases referred to the
output power level.
Here constant $I_{\mathrm{C}}$ is achieved by using the resistive bias option and adapting the voltage down at higher temperatures to get a more ideal comparison. For constant $V_{\mathrm{BE}}$ the voltage is kept constant and the slight difference due to the changing voltage drop over the biasing resistor is neglected.

\subsection{Two-Tone Results}
For constant $V_{\mathrm{BE}}$ bias, and thus similar AM/AM compression
over different temperatures, more complicated signals are analyzed, to evaluate contributions from memory effects and AM/PM compression. For this, in Fig.~\ref{fig:imd3} measurement
results for two-tone excitation at different tone spacings are presented.

For 100\,MHz tone spacing, imbalance of lower and
upper sideband can be observed. The presence of
sideband imbalance is an indicator for a presence of memory effects~\cite{Carvalho}. Additionally, a slight reduction of linearity can be observed. For 400\,MHz both
$\mathrm{IMD3}_{\mathrm{lower}}$ and $\mathrm{IMD3}_{\mathrm{upper}}$ have similar values, which indicates lowered memory effects, but there is a strong degradation in IMD3 at $80\,^{\circ}$C. For a fixed IMD3 of $-25$ dBc, $P_{\mathrm{out}}$ drops by 2\,dB. For 800\,MHz spacing the IMD3 of the PA does worsen slightly for higher temperatures, with $\mathrm{IMD3}_{\mathrm{lower}}$ and $\mathrm{IMD3}_{\mathrm{upper}}$ being close together.

Following~\cite{IMD_phase_imbalance}, the observed memory effects can be
separated into bias-line and thermal contributions. As shown
in~\cite{Boumaiza2003}, a thermal model can be used to approximate the
dominant thermal pole. The open-source compact model of the predecessor
technology yields a dominant thermal pole at approximately
\SI{29}{\mega\hertz} for the employed geometry~\cite{IHPOpenPDK}, which
indicates that thermal memory effects are not completely suppressed at a
tone spacing of \SI{100}{\mega\hertz}. The reduction of sideband
imbalance when increasing $C_1$ and $C_2$, which affect the
baseband impedance, supports the presence of bias-line memory effects at
this spacing as well.

The general IMD3 degradation over temperature is attributed to a static shift of the
operating point, since the AM/PM nonlinearity already degrades under CW excitation.
\pgfplotsset{
    imd3base/.style={
        width=0.85in,
        height=0.65in,
        scale only axis,
        xlabel={\tiny $P_{\mathrm{out,tot}}$ (dBm)},
        label style={font=\tiny},
        tick label style={font=\tiny},
        grid=major,
        grid style={gray!30},
        every axis title/.style={at={(0.5,1)}, above, yshift=-2pt},
    },
}

\begin{figure}[t]
\centering
\begin{tikzpicture}

\begin{axis}[
    name=a,
    imd3base,
    ylabel={\tiny IMD3 (dBc)},
    title={\tiny (a) 100\,MHz},
]
\addplot[forget plot, croom, solid, line width=0.6pt, mark=*, mark size=0.6pt,
    mark options={fill=croom}]
    table[col sep=tab, x=Ptot, y=IMD3L]{plots/data/2tone/imd3_100MHz_20C.dat};
\addplot[forget plot, croom, dashed, line width=0.6pt, mark=triangle*, mark size=0.6pt,
    mark options={fill=croom}]
    table[col sep=tab, x=Ptot, y=IMD3H]{plots/data/2tone/imd3_100MHz_20C.dat};
\addplot[forget plot, chot, solid, line width=0.6pt, mark=square*, mark size=0.6pt,
    mark options={fill=chot}]
    table[col sep=tab, x=Ptot, y=IMD3L]{plots/data/2tone/imd3_100MHz_80C.dat};
\addplot[forget plot, chot, dashed, line width=0.6pt, mark=triangle*, mark size=0.6pt,
    mark options={fill=chot}]
    table[col sep=tab, x=Ptot, y=IMD3H]{plots/data/2tone/imd3_100MHz_80C.dat};
\end{axis}

\begin{axis}[
    name=b,
    at={(a.outer south east)}, anchor=outer south west,
    xshift=0.1cm,
    imd3base,
    ylabel={}, yticklabels={},
    title={\tiny (b) 400\,MHz},
]
\addplot[forget plot, croom, solid, line width=0.6pt, mark=*, mark size=0.6pt,
    mark options={fill=croom}]
    table[col sep=tab, x=Ptot, y=IMD3L]{plots/data/2tone/imd3_400MHz_20C.dat};
\addplot[forget plot, croom, dashed, line width=0.6pt, mark=triangle*, mark size=0.6pt,
    mark options={fill=croom}]
    table[col sep=tab, x=Ptot, y=IMD3H]{plots/data/2tone/imd3_400MHz_20C.dat};
\addplot[forget plot, chot, solid, line width=0.6pt, mark=square*, mark size=0.6pt,
    mark options={fill=chot}]
    table[col sep=tab, x=Ptot, y=IMD3L]{plots/data/2tone/imd3_400MHz_80C.dat};
\addplot[forget plot, chot, dashed, line width=0.6pt, mark=triangle*, mark size=0.6pt,
    mark options={fill=chot}]
    table[col sep=tab, x=Ptot, y=IMD3H]{plots/data/2tone/imd3_400MHz_80C.dat};
\end{axis}

\begin{axis}[
    name=c,
    at={(b.outer south east)}, anchor=outer south west,
    xshift=0.1cm,
    imd3base,
    ylabel={}, yticklabels={},
    title={\tiny (c) 800\,MHz},
]
\addplot[forget plot, croom, solid, line width=0.6pt, mark=*, mark size=0.6pt,
    mark options={fill=croom}]
    table[col sep=tab, x=Ptot, y=IMD3L]{plots/data/2tone/imd3_800MHz_20C.dat};
\addplot[forget plot, croom, dashed, line width=0.6pt, mark=triangle*, mark size=0.6pt,
    mark options={fill=croom}]
    table[col sep=tab, x=Ptot, y=IMD3H]{plots/data/2tone/imd3_800MHz_20C.dat};
\addplot[forget plot, chot, solid, line width=0.6pt, mark=square*, mark size=0.6pt,
    mark options={fill=chot}]
    table[col sep=tab, x=Ptot, y=IMD3L]{plots/data/2tone/imd3_800MHz_80C.dat};
\addplot[forget plot, chot, dashed, line width=0.6pt, mark=triangle*, mark size=0.6pt,
    mark options={fill=chot}]
    table[col sep=tab, x=Ptot, y=IMD3H]{plots/data/2tone/imd3_800MHz_80C.dat};
\end{axis}

\begin{axis}[
    at={($(a.outer south)!0.5!(c.outer south)$)},
    anchor=north,
    yshift=-0.12cm,
    width=0pt, height=0pt,
    scale only axis,
    axis lines=none, ticks=none,
    xmin=0, xmax=1, ymin=0, ymax=1,
    legend style={
        font=\tiny,
        anchor=north,
        fill=white,
        draw=gray!60,
        inner sep=1pt,
        /tikz/every even column/.append style={column sep=0.1cm},
    },
    legend columns=4,
    legend cell align=left,
]
\addlegendimage{croom, solid, line width=0.6pt, mark=*, mark size=0.6pt, mark options={fill=croom}}
\addlegendentry{$25\,^{\circ}$C lower}
\addlegendimage{croom, dashed, line width=0.6pt, mark=triangle*, mark size=0.6pt, mark options={fill=croom}}
\addlegendentry{$25\,^{\circ}$C upper}
\addlegendimage{chot, solid, line width=0.6pt, mark=square*, mark size=0.6pt, mark options={fill=chot}}
\addlegendentry{$80\,^{\circ}$C lower}
\addlegendimage{chot, dashed, line width=0.6pt, mark=triangle*, mark size=0.6pt, mark options={fill=chot}}
\addlegendentry{$80\,^{\circ}$C upper}
\end{axis}

\end{tikzpicture}
\caption{Measured IMD3 vs.\ total output power for (a) 100\,MHz,
(b) 400\,MHz, and (c) 800\,MHz two-tone spacing at \SI{39}{\giga\hertz} for $25\,^{\circ}$C
and $80\,^{\circ}$C.}
\label{fig:imd3}
\end{figure}
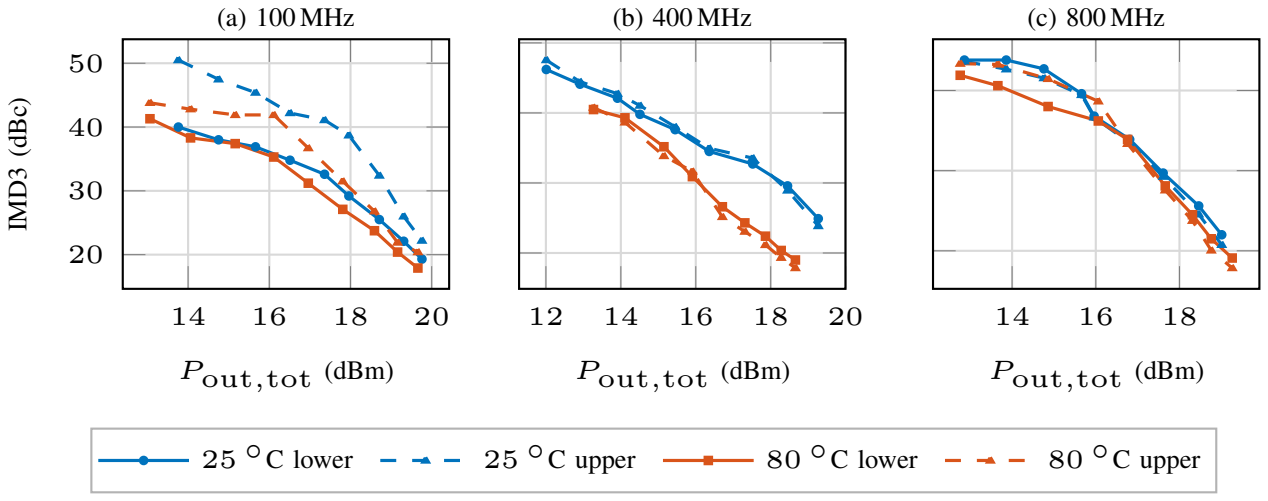

\subsection{Modulated Signal Results}
\begin{figure}[t]
\centering
\begin{minipage}[b]{0.43\columnwidth}
    \centering
    \includegraphics[width=\linewidth]{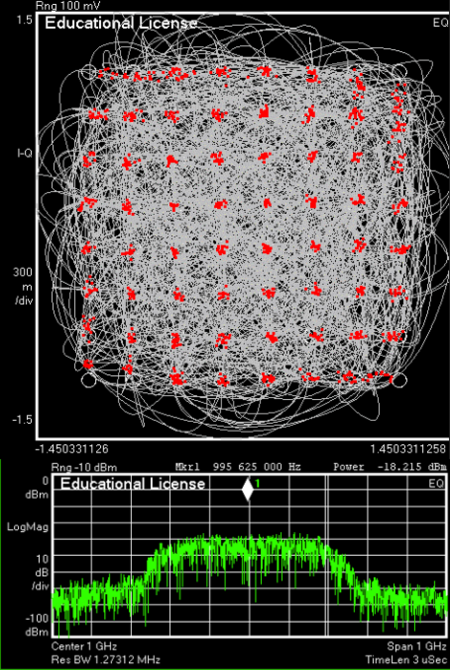}
    \centerline{\scriptsize (a) $25\,^{\circ}$C}
    \vspace{0.1cm}
    {\scriptsize
    \begin{tabular}{ll}
        ACPR            & $-30$\,dBc \\
        EVM             & $-25$\,dB \\
        $P_{\mathrm{out,avg}}$ & 18\,dBm \\
        $\mathrm{PAE}_{\mathrm{avg}}$ & $12.3\,\%$ \\
    \end{tabular}}
\end{minipage}
\hfill
\begin{minipage}[b]{0.43\columnwidth}
    \centering
    \includegraphics[width=\linewidth]{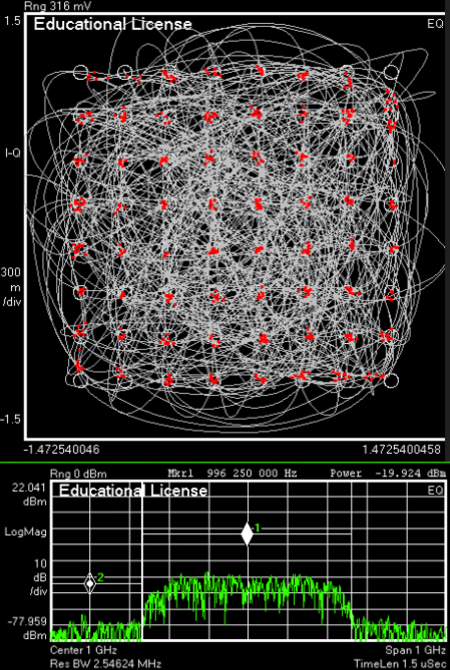}
    \centerline{\scriptsize (b) $80\,^{\circ}$C}
    \vspace{0.1cm}
    {\scriptsize
    \begin{tabular}{ll}
        ACPR            & $-30.1$\,dBc \\
        EVM             & $-25.1$\,dB \\
        $P_{\mathrm{out,avg}}$ & 16.3\,dBm \\
        $\mathrm{PAE}_{\mathrm{avg}}$ & $9.3\,\%$ \\
    \end{tabular}}
\end{minipage}
\caption{Measured 64-QAM constellation and output spectrum at \SI{39}{\giga\hertz} for
$25\,^{\circ}$C and $80\,^{\circ}$C, 400\,MBaud, $\alpha = 0.35$.}
\label{fig:modmeas}
\end{figure}

To verify the degradation, modulated signal measurements
are taken. For this, a 400\,MBaud 64-QAM signal with a roll-off factor of
$\alpha = 0.35$ was chosen. The results are shown in
Fig.~\ref{fig:modmeas}. For a fixed EVM of $-25$\,dB, a degradation of
$1.7$\,dB can be observed in the $P_{\mathrm{out}}$ of the PA. For
$25\,^{\circ}$C the PA achieves $18$\,dBm of
$P_{\mathrm{out}}$ with an EVM of $-25$\,dB and an efficiency of
$12.3\,\%$. At $80\,^{\circ}$C the linear $P_{\mathrm{out}}$ degrades to
$16.3$\,dBm and the efficiency drops to $9.3\,\%$.

\section{Conclusion}
In this paper the design of a SiGe BiCMOS power amplifier for the band from
$37.5$ to $42.5$\,GHz was presented and characterization over temperature shown. For constant
$V_{\mathrm{BE}}$ bias the PA achieves $14$\,dB gain and
$\mathrm{PAE}_{\mathrm{max}}$ of $23\,\%$ at $25\,^{\circ}$C and
$21\,\%$ at $80\,^{\circ}$C.
Two-tone measurements show the presence of memory effects through sideband imbalance at narrow spacing. A $400$\,MBaud 64-QAM modulated signal
measurement shows the linear $P_{\mathrm{out}}$ degrades by $1.7$\,dB at
$80\,^{\circ}$C. In general, constant $V_{\mathrm{BE}}$ bias shows better behaviour regarding AM/AM and AM/PM compression, as well as improved gain stability over different temperatures compared to constant $I_{\mathrm{C}}$ bias. The results show that single-tone measurements are not enough to characterize linearity loss over temperature and two-tone or modulated measurements should be taken at different temperatures for a full characterization.

\section*{Acknowledgment}
The authors would like to thank the IHE workshop and
especially Andreas Lipp for their contribution to
the measurement assembly. This work is supported by DLR
within the ESCALAS project (50RK2320A).

\end{document}